\documentclass[preprint,12pt,nopreprintline]{elsarticle}
\usepackage{amsmath,amssymb}
\biboptions{numbers,sort&compress}
\journal{}
\date{}

\usepackage[OT1]{fontenc}
\makeatletter
\newcommand{\plbappendixlabel}[1]{%
  \begingroup
  \protected@edef\@currentlabel{\@Alph\c@section}%
  \label{#1}%
  \endgroup}
\makeatother
\usepackage{graphicx}
\usepackage{xcolor}
\usepackage[colorlinks=true,linkcolor=blue,citecolor=blue,urlcolor=blue]{hyperref}
\graphicspath{{figs/}}

\ifdefined\annotswitch\else\def\annotswitch{1}\fi
\newif\ifannotate
\if1\annotswitch\annotatetrue\else\annotatefalse\fi
\definecolor{srcc}{rgb}{0.00,0.45,0.45}
\definecolor{statc}{rgb}{0.55,0.30,0.00}
\definecolor{refc}{rgb}{0.70,0.10,0.10}
\definecolor{autc}{rgb}{0.15,0.25,0.70}
\newcommand{\src}[1]{\ifannotate{\scriptsize\color{srcc}\,[\path{#1}]}\fi}

\newcommand{\eeee}{\eta\to e^+e^-e^+e^-}
\newcommand{\mmee}{\eta\to e^+e^-\mu^+\mu^-}
\newcommand{\mmmm}{\eta\to\mu^+\mu^-\mu^+\mu^-}
\newcommand{\pieeee}{\pi^0\to e^+e^-e^+e^-}
\newcommand{\Dcoh}{D_{\rm coh}}
\newcommand{\DCP}{D_{\rm CP}}

\begin{document}

\begin{frontmatter}

\title{Probing virtual-photon entanglement and identical-lepton exchange interference in double-Dalitz decays}

\author[princeton]{Yihui Lai}
\ead{yihui.lai@cern.ch}
\address[princeton]{Princeton University}
\author[northwestern]{Sitian Qian}
\ead{sitian.qian@cern.ch}
\address[northwestern]{Northwestern University}

\begin{abstract}
High-energy colliders produce large samples of light pseudoscalar mesons, whose rare double-Dalitz decays offer a promising probe of quantum entanglement between virtual photons. We propose to test the separability of the two-photon polarization state in $P\to\gamma^*\gamma^*\to\ell^+\ell^-\ell'^+\ell'^-$ decays, and demonstrate that a $5\sigma$ rejection of separability is achievable in $\eta\to\mu^+\mu^-e^+e^-$ decays under LHC-like experimental conditions. Extending the study to other pseudoscalar mesons and four-lepton decays, including identical-fermion interference effects, we assess the prospects for quantum-entanglement measurements at current and future experiments.
\end{abstract}

\end{frontmatter}


Implications from the quantum information aspect have emerged in the area of elementary particle studies. Experimentally, quantum entanglement has been studied in top-quark pairs at colliders~\cite{Afik:2020onf, ATLAS:2023fsd, CMS:2024pts, CMS:2024zkc} and in $H\to ZZ^*$ decays~\cite{Aguilar-Saavedra:2022wam, ATLAS:2026hye} and proposed with future facilities, from the upcoming High Luminosity LHC to potential Higgs factories and even muon colliders.
These efforts infer quantum spin correlations from the kinematics of decay products and test quantum-state separability within the framework of quantum mechanics~\cite{Abel:1992kz,Barr:2024djo,Abel:2025wwa,Bechtle:2025ugc}.
The interpretation of such measurements depends on how directly the underlying quantum state can be reconstructed from experimentally accessible observables. 
An ideal system should therefore have a fully reconstructible final state, a theoretically well-defined spin analyzer, and a spin density matrix with few independent parameters, as well as considerable production rate to ensure sufficient statistical power.
Double-Dalitz decays of light pseudoscalar mesons, with 2 pairs of charged leptons (usually electrons and muons) from virtual photon internal conversion, $P\to\gamma^{*}\gamma^{*}\to\ell^+\ell^-\ell'^+\ell'^-$, provide a clean realization of these requirements.

 In such double-Dalitz decays, the polarization correlations of the virtual photons can be probed through the final state lepton pairs, which act as QED polarimeters~\cite{Kroll:1955zu,Dalitz:1951aj}.
The angle between the lepton planes has been used to determine the parity of the $\pi^0$~\cite{Plano:1959zz,Samios:1962zza,KTeV:2008pev}, study $K_L\to4e$ decays~\cite{KTeV:2001nui}, and probe CP violation~\cite{Sanchez-Puertas:2018tnp,REDTOP:2022slw}.
We extend the spin-zero separability criterion~\cite{Aguilar-Saavedra:2022wam} to virtual photons and develop a test independent of the $P\gamma^*\gamma^*$ transition form factor while accounting for detector effects.
The large production rates of light pseudoscalar mesons at colliders~\cite{KLOE:2011qwm,BESIII:2026izr,CMS:2023thf,CMS:2026qbd} and proposed $\eta$ meson factories~\cite{Gan:2020aco,REDTOP:2022slw} offer promising opportunities for entanglement measurements in $P\to\gamma^{*}\gamma^{*}\to\ell^+\ell^-\ell'^+\ell'^-$ decays.
We assess the sensitivity across double-Dalitz decay modes, accounting for phase-space differences and identical-lepton interference, using published experimental yields and projections for future facilities.
Complementing entanglement studies in top-quark pairs and Higgs boson decays, the proposed measurement extends tests of quantum-state separability to the low-mass regime through the polarization correlations of virtual photons from pseudoscalar meson decays.


The joint polarization state of two virtual photons is described by a $9\times9$ density matrix. 
For a spin-zero pseudoscalar decay, the two-photon polarization state is restricted to $|++\rangle$ and $|--\rangle$, where $|h_1h_2\rangle$ denotes the photon helicities. In the basis $\{|++\rangle,|+-\rangle,|-+\rangle,|--\rangle\}$, the polarization density matrix is parametrized as
\begin{equation}
\rho(C)=\tfrac12\begin{pmatrix}1&0&0&C\\0&0&0&0\\0&0&0&0\\C^*&0&0&1\end{pmatrix},\quad
C=C_R+iC_I,\quad |C|\le1.
\label{eq:rho}
\end{equation}
The Standard Model (SM) pseudoscalar coupling gives the Bell state $(|++\rangle-|--\rangle)/\sqrt2$, corresponding to $C=-1$.

The polarization of each virtual photon is inferred from its decay $\gamma^*\to\ell^+\ell^-$, for which the polarization-analyzing response is determined by Born-level QED. The mixed-flavor final state $e^+e^-\mu^+\mu^-$ has a unique lepton pairing and no identical-fermion exchange contribution, providing a clean measurement of the polarization correlations between the two photons. In contrast, the four-electron and four-muon final states involve two interfering lepton pairings.

\begin{figure*}[t]
\centering
\includegraphics[width=\textwidth]{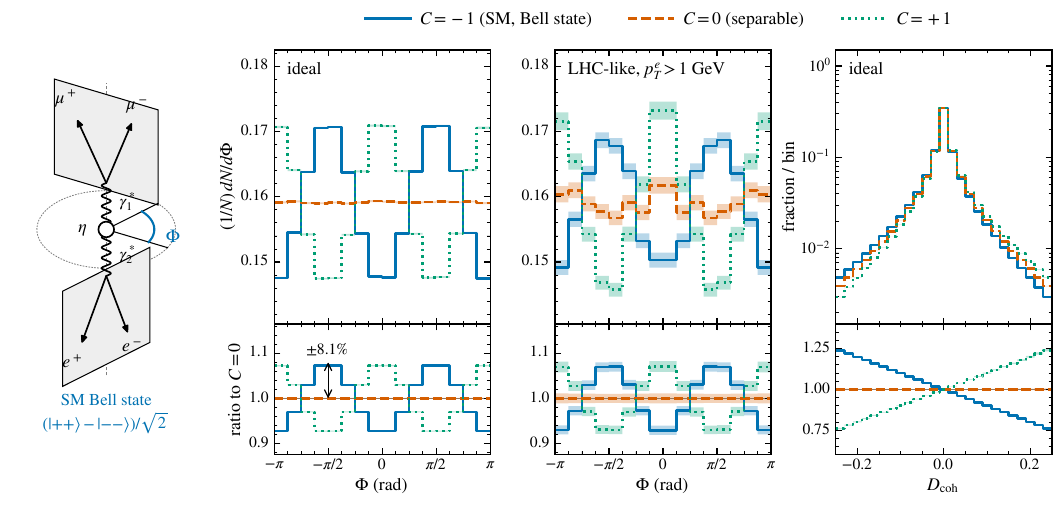}
\caption{Plane-angle distributions in $\mmee$ for the SM state ($C=-1$), the separable benchmark ($C=0$), and $C=+1$, with ratios to $C=0$. From left: definition of $\Phi$; ideal acceptance with true $\Phi$; LHC-like selection with electron $p_T>1$~GeV; coherence score $\Dcoh$ under ideal acceptance. Shaded bands denote simulation statistical uncertainties.}
\label{fig:phi}
\end{figure*}

Contracting Eq.~(\ref{eq:rho}) with the photon decay matrices gives the leading-order (LO) differential decay rate
\begin{equation}
 d\Gamma\propto K(s_1,s_2)[A+C_R B\cos2\Phi+C_I B\sin2\Phi],
\label{eq:rate}
\end{equation}
with
\begin{equation}
 A=\tfrac12(2-a_1)(2-a_2),\qquad
 B=\tfrac12a_1a_2,\qquad a_i=\beta_i^2\sin^2\theta_i,
\label{eq:AB}
\end{equation}
where $s_i$ is the squared dilepton mass, $\beta_i=\sqrt{1-4m_i^2/s_i}$, and $\theta_i$ is the angle of the negatively charged lepton relative to the dilepton flight direction in the pair rest frame. 
The oriented angle $\Phi$ between the two lepton planes in the parent rest frame is illustrated in the left panel of Fig.~\ref{fig:phi}.
The common factor $K\propto\lambda_{\rm K}^{3/2}(M^2,s_1,s_2)\beta_1\beta_2|F(s_1,s_2)|^2/(s_1s_2)$ includes phase space, photon propagators, and the $P\gamma^*\gamma^*$ transition form factor (TFF), with $\lambda_{\rm K}$ the K\"all\'en function and $M$ the parent mass. Equation~(\ref{eq:rate}) reproduces the known LO result for $C=-1$~\cite{Kampf:2018wau}.

At fixed dilepton kinematics, $B/A=[a_1/(2-a_1)][a_2/(2-a_2)]$ sets the relative amplitude of the $\Phi$ modulation. For the mixed-flavor mode, the pairing and the corresponding $(s_1,s_2)$ are unambiguous. 
The differential rate in Eq.~(\ref{eq:rate}) depends linearly on the coherence parameter $C$. The optimal observable for each component of $C$ is obtained by taking the derivative of the logarithm of the differential rate with respect to that component~\cite{Atwood:1991ka,Diehl:1993br}. Evaluated at $C=0$, the event-level optimal scores are
\begin{equation}
\Dcoh=\frac BA\cos2\Phi,\qquad
\DCP=\frac BA\sin2\Phi.
\label{eq:dcoh}
\end{equation}
The coherence statistic is $W=\sum_i\Dcoh^{(i)}$. For a spin-zero parent, separable states satisfying the equal-helicity constraint are mixtures of helicity product states~\cite{Aguilar-Saavedra:2022wam}. 
They have no off-diagonal helicity coherence, and hence $E[W]=0$ under ideal acceptance (Appendix~\ref{app:lemma}). For $C=0$ in Eq.~(\ref{eq:rho}), the variance is estimated by $S=\tfrac12\sum_i(B_i/A_i)^2$, giving the signed statistic $Z_W=-W/\sqrt S$ for the SM alternative. More general separable-state populations and detector effects require the corresponding null calibration. The orthogonal score $\DCP$ probes $C_I$.

For identical-lepton final states ($4e$ and $4\mu$), two pairings contribute to the same final state. The direct ($D$) and exchanged ($X$) amplitudes have the same structure but are evaluated with different pairings and kinematic variables. 
Their squared contributions each follow the angular form of Eq.~(\ref{eq:rate}) for the corresponding pairing. The complete amplitude is $\mathcal M=D-X$, with the relative sign fixed by Fermi statistics~\cite{Kampf:2018wau}. The spin-summed differential rate is proportional to $|D|^2+|X|^2+I$, where $|D|^2$ and $|X|^2$ denote the spin-summed squared amplitudes and $I=-2\,\mathrm{Re}\sum_{\mathrm{spins}}DX^*$ is their interference term.

To study the exchange interference, the differential rate is parametrized as
\begin{equation}
P(\lambda)\propto |D|^2+|X|^2+\lambda I,
\label{eq:lambda}
\end{equation}
where $\lambda=1$ corresponds to the antisymmetrized amplitude and $\lambda=0$ to an incoherent sum of the two pairings. 
The event-level observable $O=\ln[P(1)/P(0)]=\ln[1+I/(|D|^2+|X|^2)]$ quantifies how exchange interference changes the differential rate at the event kinematics. Its sum gives the log-likelihood ratio between the two hypotheses, apart from a term normalizing their total rates.

The $\lambda=0$ distribution is a benchmark, not a consistent theory of identical fermions or a separable-state hypothesis. A fitted $\lambda$ different from unity would indicate a discrepancy with the assumed interference model, including its vertex structure, transition form factor, and radiative corrections. Exchange interference has been calculated~\cite{Hunt:1970hm,Barker:2002ib,Kampf:2018wau} and included in experimental fits~\cite{KTeV:2008pev,KLOE:2011qwm}.

To estimate the event samples needed for the coherence and exchange-interference tests, double-Dalitz decays are simulated using \texttt{EtaDecayer}, a custom \textsc{Pythia}~8 decay plugin~\cite{Bierlich:2022pfr}. The LO matrix element includes the direct and exchanged amplitudes and their interference. The factorized double-virtual TFF, $F(s_1,s_2)=F(s_1)F(s_2)$~\cite{Escribano:2015vjz}, uses the single-virtual parametrization of Ref.~\cite{Escribano:2015nra}. The modeled detector response includes selection requirements and parametrized angular smearing, not full reconstruction. Backgrounds, angular-dependent efficiencies, radiative corrections, and alternative TFF assumptions are examined separately.

Three scenarios are considered. 
(a)~\emph{Ideal}: all generated decays are retained with true kinematics. 
(b)~\emph{LHC-like}: the selection requires two opposite-sign muons with $p_T>4$ and $>3$~GeV and pseudorapidity $|\eta_\mu|<2.4$, following a low-mass dimuon trigger~\cite{CMS:2024zhe}. Electrons are required to have $p_T>2$~GeV, as in the published $\mmee$ analysis~\cite{CMS:2026qbd}, or lower assumed thresholds of 1 or 0.5~GeV, with $|\eta_e|<2.5$. For $\mmmm$, all four muons are required to have $p_T>2$~GeV. 
The $\eta$ transverse-momentum spectrum is based on the ALICE 13~TeV measurement~\cite{ALICE:2024vgi}, with the rapidity shape taken from \textsc{Pythia}~8. Lepton directions are smeared using a multiple-scattering model~\cite{ParticleDataGroup:2024cfk} corresponding to one pixel module with $0.8\%$ of a radiation length $X_0$~\cite{CMSTrackerGroup:2020edz}.
(c)~\emph{Fixed-target-like}: the $\eta$ meson is produced at rest, with $|\cos\theta_\ell|<0.96$ for all leptons and $0.7\%\,X_0$ of material, following the proposed REDTOP detector conditions~\cite{REDTOP:2022slw}.

\begin{figure}[t]
\centering
\includegraphics[width=0.70\linewidth,height=0.48\textheight,keepaspectratio]{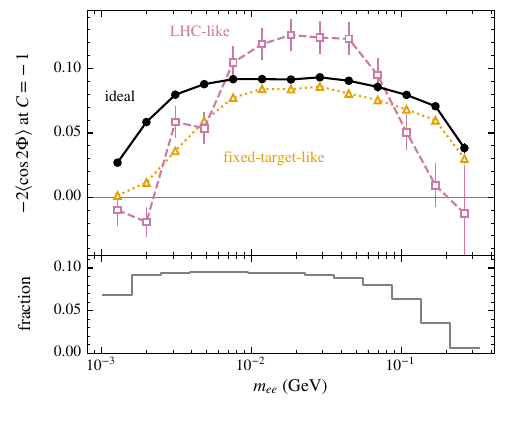}
\caption{Angular modulation amplitude $-2\langle\cos2\Phi\rangle$ at $C=-1$ in $\mmee$ versus the electron-pair invariant mass, for ideal acceptance, the LHC-like selection (electron $p_T>1$~GeV, ALICE $\eta$ spectrum, angular smearing), and the fixed-target-like selection ($\eta$ at rest, $|\cos\theta_\ell|<0.96$, angular smearing). Error bars denote simulation statistical uncertainties. Lower panel: fraction of all decays per mass interval. The baseline event-count study uses electron $p_T>2$~GeV.}
\label{fig:apower}
\end{figure}

Figure~\ref{fig:phi} shows the predicted $\Phi$ distributions for $\mmee$ under ideal and LHC-like conditions, for $C=-1$, $0$, and $+1$. The corresponding distributions of the coherence score $\Dcoh$ under ideal conditions are shown in the right panel. These distributions are integrated over the accepted phase space, while the angular modulation depends on the dilepton kinematics through $B/A$. Figure~\ref{fig:apower} shows the modulation amplitude, $-2\langle\cos2\Phi\rangle$ for $C=-1$, as a function of the electron-pair invariant mass. The modulation decreases near threshold, where $\beta_e\to0$. With LHC-like angular smearing, it is lost below $m_{ee}\approx3$~MeV and reduced by about one third up to 7~MeV, as the electron-pair opening angle becomes comparable to the multiple-scattering angle.

In the LHC-like panel of Fig.~\ref{fig:phi}, the $C=+1$ modulation appears larger than the SM one. The acceptance alone produces a $\cos2\Phi$ modulation at $C=0$, $2\langle\cos2\Phi\rangle=+0.012$, with the sign of the $C=+1$ signal, which enhances the $C=+1$ modulation ($+0.089$) and reduces the SM one ($-0.066$, compared with $\mp0.081$ under ideal acceptance). Templates without the acceptance would therefore bias the fitted $C_R$ toward $+1$. For the same reason, the acceptance produces a nonzero $W$ even for separable states, whose ideal $\Phi$ distribution is uniform. This offset is removed with a rotation method. For each event, the electron pair is rotated about its flight direction to many angles, which changes only $\Phi$. The rotated copies pass through the same simulated selection and angular resolution, and their mean score is the expected score of that event under any separable state. Subtracting it from the observed score removes the acceptance offset for every separable state, independently of the TFF and of the helicity populations, provided the detector response is modeled correctly.

For $\pieeee$ and $\eeee$, the two possible lepton pairings make the definition of $\Phi$ ambiguous. The pairing with the smaller $\sqrt{s_1}+\sqrt{s_2}$ is selected to calculate $\Phi$ and $B/A$, as it approximates the dominant contribution. Interference between the two pairings introduces angular correlations even for the $C=0$ benchmark. For $\eeee$, the predicted angular distribution at $C=0$ gives $2\langle\cos\Phi\rangle=+0.076$ and $2\langle\cos2\Phi\rangle=+0.029$, compared with $2\langle\cos2\Phi\rangle=-0.175$ in the SM. Neglecting the exchange contribution would introduce a bias of $\Delta C_R=0.026$ in the extracted coherence parameter for both $\eeee$ and $\pieeee$.

\begin{figure}[t]
\centering
\includegraphics[width=0.70\linewidth,height=0.48\textheight,keepaspectratio]{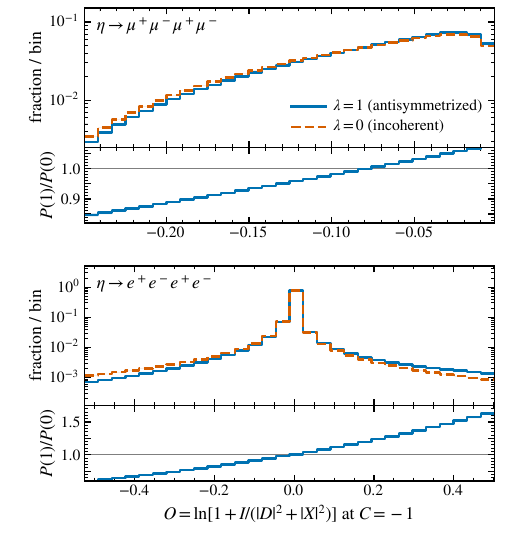}
\caption{Predicted distributions of the exchange observable $O$ for $\lambda=1$ (solid) and $\lambda=0$ (dashed) in $\mmmm$ (top) and $\eeee$ (bottom), under ideal acceptance. The lower panels show the ratio $P(1)/P(0)$ of the normalized distributions, Eq.~(\ref{eq:lambda}).}
\label{fig:exchange}
\end{figure}

For $\mmmm$, the limited phase space keeps the muon pairs near threshold, suppressing the angular modulation through the factors $\beta_\mu^2$ in $B/A$. The coherence statistic $W$ therefore has negligible sensitivity in this channel, while interference between the two lepton pairings is more pronounced. The integrated interference contribution relative to the incoherent rate is $-7.7\%$, $+5.1\%$, and $+18\%$ for $C=-1$, 0, and $+1$, respectively. The interference thus depends on the assumed photon polarization state. Figure~\ref{fig:exchange} compares the predicted distributions of the exchange observable $O$ for $\lambda=1$ and $\lambda=0$ in $\mmmm$ and $\eeee$. The test of $\lambda$ assumes the SM state $C=-1$. In simulation, varying the underlying coherence while fixing $C=-1$ in the fit changes the fitted interference strength, with $d\hat\lambda/dC_R=-1.43$: an uncertainty of 0.1 on $C_R$ shifts $\hat\lambda$ by 0.14.

Table~\ref{tab:N} summarizes the number of accepted signal decays required for a median $5\sigma$ rejection under ideal acceptance, considering statistical uncertainties only. For $\mmee$, the coherence statistic $W$ tests separability, while for the $4e$ channels it tests the exchange-corrected $C=0$ benchmark, i.e., $C=0$ including the $\Phi$ modulation produced by exchange. The exchange-interference test uses the normalized likelihood ratio between $\lambda=1$ and $\lambda=0$. Median significances are estimated with the Asimov approximation~\cite{Cowan:2010js}, $Z=\sqrt{2N\,{\rm KL}}$, where KL is the Kullback--Leibler divergence between the normalized distributions under the two hypotheses, and validated with toy experiments.

For $\mmee$, the required yield increases from 3214 decays under ideal acceptance to 4090 with the LHC-like selection and reconstructed kinematics. The rotation correction is tested using separable states with different helicity populations and TFF assumptions, on simulated decays whose four-vectors are smeared in direction and by 1--3\% in momentum; the reconstructed electron pair is rotated and the selection reapplied. The largest residual offset after reconstruction is $(0.50\pm0.58)\%$ of the SM signal, consistent with zero, compared with $9$--$11\%$ without the correction.

\begin{table}[t]
\caption{Accepted signal decays required for a median $5\sigma$ rejection under ideal acceptance, considering statistical uncertainties only. The $\mmee$ result tests separability, the $4e$ results test the exchange-corrected $C=0$ benchmark, and the $\mmmm$ result tests exchange interference between $\lambda=1$ and $\lambda=0$ at $C=-1$.}
\label{tab:N}
\centering
\begin{tabular}{@{}lrl@{}}
\hline
Channel & $N(5\sigma)$ & Test \\
\hline
$\mmee$ & 3214 & Separability ($W$) \\
$\eeee$ & 551 & Coherence benchmark ($W$) \\
$\pieeee$ & 642 & Coherence benchmark ($W$) \\
$\mmmm$ & 7586 & Exchange interference ($O$) \\
\hline
\end{tabular}
\end{table}


The yields in Table~\ref{tab:N} assume pure signal samples, with simplified detector acceptance and angular resolution. We further assess the impact of backgrounds, reconstruction efficiency, radiative corrections, and transition form factor uncertainties on the projected sensitivities.

Background contamination reduces the statistical sensitivity, while uncertainties in the background rate and angular distribution can bias the measured coherence or exchange interference. For a known background fraction $f_b$ with the same observable distribution as the null hypothesis and a systematic uncertainty $\sigma_{\rm sys}$ on $C_R$ (or $\lambda$), the median significance for $N$ observed signal decays becomes
\begin{equation}
Z(N)=\left[\frac{N(5\sigma)}{25N(1-f_b)}+\frac{\sigma_{\rm sys}^2}{(1-f_b)^2}\right]^{-1/2},
\label{eq:zn}
\end{equation}
where $N(5\sigma)$ is the statistical-only requirement and the tested hypotheses differ by one unit of $C_R$ (or $\lambda$). Equation~(\ref{eq:zn}) adds in quadrature the statistical uncertainty, $\tfrac15[N(5\sigma)/N(1-f_b)]^{1/2}$, and the systematic uncertainty, diluted to $\sigma_{\rm sys}/(1-f_b)$ by the background; it agrees with binned Asimov fits within 2\%. Without systematic uncertainties the required yield increases by $1/(1-f_b)$, while a nonzero $\sigma_{\rm sys}$ limits $Z$ to $(1-f_b)/\sigma_{\rm sys}$. 

A potential background to $\mmee$ is $\eta\to\mu^+\mu^-\gamma$ followed by photon conversion in detector material. In the published CMS analysis, this contribution accounts for approximately 3\% of events in the signal mass window~\cite{CMS:2026qbd}. Conversions are not expected to follow the null-hypothesis shape, since the real photon shares the entangled state and its conversion is sensitive to the linear polarization. Given their small contribution, this departure is neglected here, and all backgrounds are modeled with the null-hypothesis shape; a measurement would require simulated conversion templates.

An important detector uncertainty is the reconstruction efficiency as a function of the angle between the lepton planes. An efficiency modulation proportional to $1+\epsilon\cos2\Phi$ can mimic photon coherence. Fitting simulated samples weighted by this efficiency with the nominal templates, the fitted coherence changes by $d\hat C_R/d\epsilon=6.2$ in the LHC-like scenario, compared with 5.5 under ideal acceptance. Since the tested hypotheses differ by one unit of $C_R$, a $5\sigma$ test requires this shift to stay well below 0.2, i.e., control of the angular efficiency at approximately the 0.01 level, potentially using tracking-efficiency measurements for closely separated leptons. Allowing $\epsilon$ to vary freely in the fit reduces the sensitivity, increasing the required event count by a factor of 1.7 under ideal acceptance in the unbinned study: a modulation common to all events is then absorbed by $\epsilon$, and only the event-to-event variation of $B/A$ carries information. For the exchange-interference test, the efficiency variation with the observable $O$ must be controlled at approximately the 0.5\% level.

Next-to-leading-order (NLO) QED corrections in the soft-photon approximation change the predicted $\eta$ decay widths by $-24\%$ for $\eeee$, $-9.0\%$ for $\mmee$, and $+4.6\%$ for $\mmmm$~\cite{Kampf:2018wau}. The correction for $\mmmm$ is comparable in magnitude to its exchange-interference contribution. Two illustrative models of differential radiative effects are applied to the LO decays and fitted with LO templates: real-photon emission generated with \textsc{Photos}++~\cite{Davidson:2010ew}, with the photons discarded, and an event weight given by the product of Sommerfeld factors~\cite{Sommerfeld:1931qaf} over the six lepton pairs, attractive for opposite and repulsive for like charges. They produce negligible false coherence at $C=0$ and shift the fitted $C_R$ by less than $0.01$ statistical standard deviations. For $\mmmm$, the Coulomb model shifts the fitted $\lambda$ by $-0.12$ statistical standard deviations ($-0.45$ from like-sign pairs alone), and real emission by $+0.11$. 

The TFF introduces model dependence in the exchange-interference test. Replacing the default TFF with $F=1$ changes the integrated $\mmmm$ interference contribution from $-7.67\%$ to $-7.44\%$, but shifts the fitted $\lambda$ by $+0.16$ under ideal acceptance and $+0.18$ in the LHC-like scenario. Variations of the TFF slope by $\pm5\%$, within current experimental constraints, and a non-factorizing factor $(1+d\,b^2s_1s_2)$ with $d=\pm1$, where $b$ is the TFF slope, each shift $\hat\lambda$ by less than $0.1$ statistical standard deviations. For each variation, the direct, exchange, and interference terms are reweighted with their own TFF products, and the reweighted sample is fitted with the nominal templates. For $\mmee$, the TFF affects the phase-space population and statistical sensitivity but cancels from the conditional angular distribution at fixed dilepton masses and polar angles. The same $\mmee$ data also constrain the TFF input of the exchange test: the dilepton-mass distributions measure the TFF slope, with projected relative precisions, from the Fisher information of the $(s_1,s_2)$ distribution, of 11\% for 1100 decays and 1.2\% for $10^5$ decays under ideal acceptance and LO assumptions, compared with existing precisions of 4--6\% from $\eta\to\ell^+\ell^-\gamma$~\cite{NA60:2016nad,Adlarson:2016hpp}.

\begin{figure}[t]
\centering
\includegraphics[width=0.70\linewidth,height=0.48\textheight,keepaspectratio]{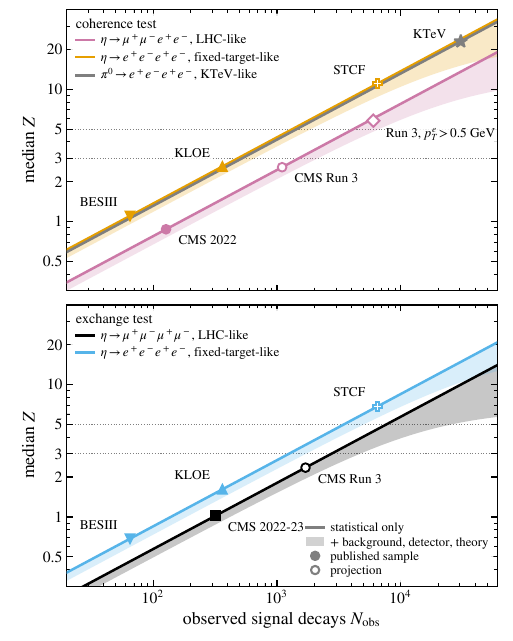}
\caption{Median significance versus the number of observed signal decays for the coherence (top) and exchange-interference (bottom) tests. Solid lines are statistical only. Shaded bands extend to a background fraction $f_b=0.25$ with the null-hypothesis shape, an angular-efficiency uncertainty ($\delta\epsilon=0.01$ for coherence, a 0.5\% slope in $O$ for exchange), and, for exchange, theory variations at $C=-1$ added in quadrature (TFF slope $\pm5\%$, $d=\pm1$, like-sign Coulomb and real-emission models; $\sigma_{\rm sys}(\lambda)=0.085$ for $\mmmm$), using Eq.~(\ref{eq:zn}); NLO Coulomb effects are not evaluated for $\eeee$. Filled markers: published samples; open markers: projections. The $\pieeee$ line corresponds to the KTeV-pairing estimate in the text.}
\label{fig:nobs}
\end{figure}

Figure~\ref{fig:nobs} compares published and projected sample sizes with the expected sensitivity; these significances are model projections, not measurements. KTeV analyzed 30\,511 $\pieeee$ candidates with exchange and radiative corrections included in its fit~\cite{KTeV:2008pev}. For this sample size, the plane-angle asymmetry with the KTeV pairing predicts approximately $23\sigma$ separation between $C=-1$ and the $C=0$ benchmark: its statistical uncertainty is 0.008, while our model predicts asymmetries of 0.186 for $C=-1$ and $-0.003$ for $C=0$. For $\eeee$, the $362\pm29$ KLOE decays~\cite{KLOE:2011qwm} and the approximately 65 BESIII decays~\cite{BESIII:2026izr} imply coherence sensitivities of 2.6 and 1.1--1.5 standard deviations, respectively, for fixed-target-like (BESIII: up to ideal) acceptance and without background.

At the LHC, CMS reported $127\pm13$ $\mmee$ decays in $38.0~{\rm fb}^{-1}$~\cite{CMS:2026qbd} and $320\pm22$ $\mmmm$ decays in $62.6~{\rm fb}^{-1}$~\cite{CMS:2026bhp}. These samples correspond to expected sensitivities of approximately $0.9\sigma$ for coherence and $1.0\sigma$ for exchange interference for the LHC-like selection. 
Scaling the published yields to the approximately $330~{\rm fb}^{-1}$ recorded in Run~3, assuming unchanged trigger and reconstruction efficiencies, gives about 1100 $\mmee$ and 1700 $\mmmm$ decays, with projected significances of $2.6\sigma$ and $2.3\sigma$, respectively. 
Under the same assumptions, approximately $1200~{\rm fb}^{-1}$ and $1500~{\rm fb}^{-1}$ would be required for $5\sigma$. Lowering the electron $p_T$ threshold to 0.5~GeV increases the modeled $\mmee$ acceptance by a factor of 5.4, reducing the projected luminosity requirement to approximately $250~{\rm fb}^{-1}$. However, electrons with $p_T\lesssim0.74$~GeV do not reach the CMS barrel calorimeter, so this improvement would require electron identification using tracking information. These projections consider statistical uncertainties only. The exchange-interference test assumes $C=-1$, since the expected $\mmee$ sample would not sufficiently constrain the dependence of the fitted $\lambda$ on the photon polarization state.

A proposed super $\tau$-charm factory aims to achieve approximately 100 times the luminosity of BEPCII~\cite{Achasov:2023gey}. Scaling the BESIII yield, obtained with $10^{10}$ $J/\psi$ decays, to $10^{12}$ $J/\psi$ decays gives approximately $6.5\times10^3$ $\eeee$ decays, corresponding to expected significances of $11\sigma$ for coherence and $6.8\sigma$ for exchange interference under the fixed-target-like detector model, which treats the $\eta$ as at rest (in $J/\psi\to\gamma\eta$ it carries about 1.5~GeV). These projections assume unchanged reconstruction efficiencies and no background. The $\mmee$ and $\mmmm$ channels are expected to yield substantially smaller samples because of their lower branching fractions. REDTOP proposes producing $5.1\times10^{13}$ $\eta$ mesons per year~\cite{REDTOP:2022slw}. Under the assumed detector model, the required event samples for both measurements could be accumulated in about 0.05 years at full efficiency and without background, with $\mmmm$ setting the largest requirement. At these event yields, detector-response uncertainties and theoretical modeling would become the main limitations. The projected $\mmee$ sample could constrain the coherence-dependent bias on the fitted exchange parameter to $\Delta\lambda\lesssim0.01$.

In summary, double-Dalitz decays of light pseudoscalar mesons extend collider tests of quantum entanglement from top-quark pairs and Higgs boson decays to virtual photons at low mass, with a fully reconstructed final state and a QED polarimeter for each photon.

In the mixed-flavor $\mmee$ channel, the coherence statistic tests the separability of the two-photon polarization state, with detector-acceptance effects corrected using a rotation-based method. A median $5\sigma$ rejection of separability requires approximately $3.2\times10^3$ accepted decays under ideal conditions and $4.1\times10^3$ with LHC-like acceptance and angular resolution, considering statistical uncertainties only. CMS already records these decays: scaled to the Run~3 luminosity, the published yields give $2.6\sigma$, and improved low-$p_T$ electron reconstruction or about $1.2~{\rm ab}^{-1}$ would reach $5\sigma$. These results suggest a promising sensitivity reach with the HL-LHC.

For identical-lepton final states, interference between the two possible lepton pairings introduces additional angular correlations. The $4e$ channels provide stronger sensitivity to coherence within the assumed photon-state model, while $\mmmm$ probes exchange interference, requiring approximately $7.6\times10^3$ accepted decays for a median $5\sigma$ discrimination under ideal conditions. Existing experimental samples provide opportunities to study these effects, and upcoming HL-LHC running, future collider and meson-factory data could substantially extend their reach. Precise measurements will require control of detector-dependent angular efficiencies, backgrounds, and radiative corrections.

\appendix

\section{Separable states and the plane angle}\plbappendixlabel{app:lemma}
For $\gamma^*\to\ell^-\ell^+$, let $(\theta,\varphi)$ be the polar and azimuthal angles of $\ell^-$ in the pair rest frame, $\beta$ the lepton velocity, and $a=\beta^2\sin^2\theta$.
Up to a common factor and phase conventions, the Born-level decay matrix in the photon helicity basis ($h,h'\in\{+,0,-\}$) is $L_{++}=L_{--}=1-\tfrac12a$, $L_{00}=1-\beta^2\cos^2\theta$, $L_{+-}=\tfrac12a\,e^{-2i\varphi}$, and $|L_{\pm0}|=\beta^2\sin\theta|\cos\theta|/\sqrt2$ with $L_{\pm0}\propto e^{\mp i\varphi}$.
The rate is $\sum_{h,h'}\rho_{hh,h'h'}L^{(1)}_{hh'}L^{(2)}_{hh'}$ times $K$.
The relative azimuth enters only through $\Phi$ in the off-diagonal terms: $\rho_{++,--}$ gives the $\cos2\Phi$ and $\sin2\Phi$ terms of Eq.~(\ref{eq:rate}), and coherences with $|00\rangle$ would give $\cos\Phi$ and $\sin\Phi$ terms.

A product vector $|u\rangle\otimes|v\rangle$, with components $u_iv_j$, lies in ${\rm span}\{|{++}\rangle,\allowbreak|00\rangle,\allowbreak|{--}\rangle\}$ only if $u_iv_j=0$ for $i\neq j$, i.e., only if it is a basis vector.
A separable state is a convex sum of projectors onto such vectors and is therefore diagonal in the helicity basis~\cite{Aguilar-Saavedra:2022wam}.
Its rate, $\sum_hp_{hh}L^{(1)}_{hh}L^{(2)}_{hh}$ with populations $p_{hh}=\rho_{hh,hh}$, does not depend on $\Phi$.
The conditional $\Phi$ distribution at fixed $(s_i,\theta_i)$ is therefore uniform, and $E[W]=0$, for every separable state, independently of the TFF and without a parity assumption.
The argument assumes that quantum mechanics holds, that the parent has spin zero and decays through two photons, that the decay matrix is the Born-level one, that the two lepton pairs do not interact after the photon decays, and that the pairs are distinguishable.

\bibliographystyle{elsarticle-num-names}
\bibliography{refs}

\end{document}